\ifdefined\pdfoutput
  \pdfoutput=1
\fi
\documentclass[final,5p,times,twocolumn,numbers]{elsarticle}
\usepackage{amssymb}
\usepackage{bm}
\usepackage{amsmath}
\usepackage[colorlinks=true,linkcolor=blue,citecolor=blue,urlcolor=blue]{hyperref}

\newcommand{\dd}{\mathrm{d}}
\newcommand{\lie}{\mathcal{L}}
\newcommand{\bfL}{\mathbf{L}}
\newcommand{\bfE}{\mathbf{E}}
\newcommand{\bfTheta}{\bm{\Theta}}
\newcommand{\bfomega}{\bm{\omega}}
\newcommand{\bfJ}{\mathbf{J}}
\newcommand{\bfQ}{\mathbf{Q}}
\newcommand{\bfC}{\mathbf{C}}
\newcommand{\bfk}{\mathbf{k}}
\newcommand{\bfB}{\mathbf{B}}
\newcommand{\bfA}{\mathbf{A}}
\newcommand{\bfF}{\mathbf{F}}
\newcommand{\bfeps}{\bm{\epsilon}}

\makeatletter
\def\ps@pprintTitle{%
  \let\@oddhead\@empty
  \let\@evenhead\@empty
  \let\@oddfoot\@empty
  \let\@evenfoot\@oddfoot
}
\makeatother

\begin{document}

\begin{frontmatter}

\title{Resolving the Coupling Constant Problem in Black Hole Thermodynamics}

\author[1]{Peng Yu}
\ead{ypeng123@stu.xjtu.edu.cn}
\author[1]{Yuan Zhong\corref{cor1}}
\ead{zhongy@xjtu.edu.cn}
\address[1]{MOE Key Laboratory for Nonequilibrium Synthesis and Modulation of Condensed Matter, School of Physics, Xi'an Jiaotong University, Xi'an, 710049, Shaanxi, China}
\cortext[cor1]{Corresponding author.}

\begin{abstract}
Extended black hole thermodynamics treats couplings as state variables to unlock rich phase transitions and reconcile the first law with the Smarr relation. However, couplings define a fixed theory rather than a black hole state. We trace this coupling constant problem to conflating active state variations with passive dimensional scaling. Direct coupling variations generically break on-shell presymplectic-current conservation, obstructing a slice-independent Hamiltonian description, and render charge variations surface-dependent or non-integrable. Within the fixed-coupling solution phase space formalism, exact symmetries yield the standard first law while the Noether identity independently retains bulk coupling terms in the Smarr relation. In a first-order dual Bardeen model, this framework recovers the area law, resolves the temperature and potential mismatches, and shows that regularity fixes the state at given magnetic charge, precluding canonical phase transitions. Genuinely new state variables require additional integration constants.
\end{abstract}

\end{frontmatter}

\section{Introduction}
\label{sec:introduction}
Black hole mechanics parallels ordinary thermodynamics by relating equilibrium states of a fixed gravitational theory through their conserved charges. Over the past two decades, extended black hole thermodynamics (or ``black hole chemistry'') promotes $\Lambda$ and other Lagrangian couplings to state variables~\cite{CaldarelliCognolaKlemm2000,KastorRayTraschen2009,KubiznakMann2012,KubiznakMannTeo2017,KastorRayTraschen2010,Visser2022,GaoZhao2022,AhmedCongKubiznakMannVisser2023}, both to uncover rich phase transitions~\cite{KubiznakMann2012,CaiCaoLiYang2013,WeiLiu2015,KubiznakMannTeo2017} and to align the first law with the Smarr relation~\cite{Smarr1973,KastorRayTraschen2009,KastorRayTraschen2010}.
Yet treating theory-defining couplings as state variables poses a fundamental \emph{coupling constant problem}: comparing solutions with different couplings compares distinct theories rather than neighboring states of a single system.

To place the extended first law on firmer footing, two covariant approaches have recently been developed. The \emph{extended Iyer--Wald formalism}~\cite{XiaoTianLiu2024,ChenWuXu2025} varies couplings directly alongside the dynamical fields. As we demonstrate below, however, direct coupling variations generically violate on-shell presymplectic-current conservation, obstructing a Cauchy-slice-independent Hamiltonian description~\cite{HarlowWu2020}, and render surface-charge variations surface-dependent or non-integrable, precluding a well-defined mass state function.

Alternatively, Hajian and Tekin promote coupling constants to conserved charges by introducing auxiliary scalar and $(D-1)$-form gauge fields~\cite{HajianTekin2024}. Although mathematically consistent as an enlarged theory, this construction is not required to preserve the Smarr relation, which already follows from the Noether identity at fixed couplings. Moreover, the $(D-1)$-form carries no local propagating degrees of freedom and constrains the promoted coupling to be constant throughout spacetime. Even a dynamical completion with massive fields~\cite{HajianTekin2026} leaves the promoted coupling spacetime-constant on stationary solutions while introducing new dimensionful Lagrangian parameters, raising the question of why these new parameters should be exempt from the same promotion.

The same coupling constant problem underlies the longstanding thermodynamic puzzles of regular black holes in Einstein gravity coupled to nonlinear electrodynamics (NLED)~\cite{Bardeen1968,AyonBeatoGarcia1998,AyonBeatoGarcia2000,Bronnikov2001,Hayward2006,FanWang2016,LanYangGuoMiao2023}, producing both a mismatch between the thermodynamic and Hawking temperatures ($T_{\rm thermo} \neq T_H$) and a discrepancy between the thermodynamic and electromagnetic conjugate potentials~\cite{MaZhao2014,WuWei2025}.
As in black hole chemistry,
the fundamental question is which dimensionful
parameters entering the Smarr relation can legitimately
be varied in the first law.

These problems stem from conflating \emph{active state variations} with \emph{passive dimensional scaling}. Active variations compare neighboring solutions of one fixed theory by varying conserved charges (such as mass and entropy), yielding the first law. Passive dimensional scaling merely rescales the unit of length, so every dimensionful quantity, including fixed Lagrangian couplings, rescales with its engineering dimension, yielding the Smarr relation via Euler's theorem. 

For example, in a relativistic gas of particles with mass $m$ (at fixed particle number in units $\hbar = c = 1$), passive scaling gives $E - 3PV = m(\partial E/\partial m)_{S,V}$, yet $m$ never varies in $\dd E = T\,\dd S - P\,\dd V$. The same separation appears in black hole mechanics: as recently shown explicitly for regular Einstein--NLED black holes~\cite{Toshmatov2026}, keeping couplings fixed in the first law does not eliminate their length-scaling terms from the Smarr formula.
Mistaking such passive scaling terms for active variations forces a term-by-term match between the first law and Euler scaling, turning fixed theory parameters into spurious thermodynamic variables.

In this Letter, we first show the symplectic and charge obstructions to direct coupling variation and then formulate black hole thermodynamics via the fixed-theory solution phase space method (SPSM). This framework cleanly separates active state variations from passive dimensional scaling, recovering both the first law and the Smarr relation without auxiliary fields.
For the Bardeen model, we recover the area law and resolve both the temperature
and magnetic-potential mismatches and show that
regularity fixes the black hole state at given magnetic charge,
excluding canonical phase transitions between
regular black holes. More broadly, this establishes a covariant criterion for black hole phase transitions. Adding further state variables requires another fixed theory with extra fields or higher-derivative gravitational degrees of freedom supplying new integration constants, rather than varying couplings. We thus place fixed-coupling regular-black-hole thermodynamics~\cite{Toshmatov2026} and black hole mechanics with dimensionful couplings on a general, covariant, first-principles footing. Exact symmetries yield the conserved charges of stationary black holes, while the Noether identity gives the Smarr relation.

\section{Obstructions in the extended Iyer--Wald formalism}
Consider any diffeomorphism-invariant theory with Lagrangian $D$-form $\bfL(\Phi; \alpha)$, where $\Phi$ denotes the dynamical fields and $\alpha = \{\alpha_i\}$ are spacetime-constant couplings ($\dd\alpha_i = 0$). Whereas the ordinary covariant phase space (CPS, or Iyer--Wald) formalism~\cite{LeeWald1990,Wald1993,IyerWald1994,WaldZoupas2000} varies $\Phi$ alone on the field configuration space $\mathcal{F}$, allowing $\alpha$ to vary moves the formalism onto the extended space $\mathcal{F}\times\mathcal{A}$, where $\mathcal{A}$ is the space of couplings.

On $\mathcal{F}\times\mathcal{A}$, we decompose the extended variation as $\tilde{\delta} = \delta + \delta_\alpha$, where $\delta$ varies $\Phi$ at fixed $\alpha$ and $\delta_\alpha$ varies $\alpha$ at fixed $\Phi$~\cite{XiaoTianLiu2024}. Applying $\tilde{\delta}$ to $\bfL(\Phi;\alpha)$ yields~\cite{XiaoTianLiu2024}
\begin{equation}\label{eqvarL}
\tilde{\delta}\bfL(\Phi; \alpha) = \bfE^\Phi(\Phi; \alpha)\,\delta\Phi + \dd\bfTheta[\Phi; \delta\Phi; \alpha] + \sum_i \frac{\partial\bfL(\Phi; \alpha)}{\partial\alpha_i}\,\tilde{\delta}\alpha_i,
\end{equation}
where $\bfE^\Phi = 0$ are the field equations and $\bfTheta$ is the symplectic potential $(D-1)$-form. Because $\dd\alpha_i = 0$, $\bfL$ depends algebraically on $\alpha_i$ without spacetime derivatives. Thus varying $\alpha_i$ triggers no integration by parts, so no $\tilde{\delta}\alpha_i$ terms enter $\bfTheta$ (although unvaried couplings $\alpha_i$ enter $\bfE^\Phi$, $\bfTheta$, and the Noether charge $\bfQ_\xi$).

For two commuting extended variations $\tilde{\delta}_{n} = \delta_{n} + \delta_{\alpha,n}$ ($n = 1, 2$; $[\tilde{\delta}_1,\tilde{\delta}_2]=0$), applying $\tilde{\delta}_n$ to $\bfTheta$ induces the extended presymplectic current
\begin{equation}
\tilde{\bfomega}(\Phi; \tilde{\delta}_1, \tilde{\delta}_2) \equiv \tilde{\delta}_1\bfTheta[\Phi; \delta_2\Phi; \alpha] - \tilde{\delta}_2\bfTheta[\Phi; \delta_1\Phi; \alpha],
\end{equation}
which reduces at $\tilde{\delta}_{n}\alpha_i = 0$ to the ordinary presymplectic current $\bfomega$ ($\dd\bfomega = 0$ on shell, so the integral $\Omega_{\Sigma} \equiv \int_{\Sigma}\bfomega$ is independent of the Cauchy hypersurface $\Sigma$). Imposing $[\tilde{\delta}_1,\tilde{\delta}_2]\bfL = 0$ on Eq.~\eqref{eqvarL} under the extended on-shell conditions $\bfE^\Phi = 0$ and $\tilde{\delta}_{n}\bfE^\Phi = 0$, where $\tilde{\delta}_n(\partial\bfL/\partial\alpha_i)$ splits into $\delta_n(\partial\bfL/\partial\alpha_i)$ plus symmetric $\partial^2\bfL/\partial\alpha_j\partial\alpha_i$ terms that cancel, yields
\begin{equation}\label{eq:d_omega_tilde}
\dd\tilde{\bfomega}(\Phi; \tilde{\delta}_1, \tilde{\delta}_2) = \sum_i \left[\delta_2\!\left(\frac{\partial\bfL}{\partial\alpha_i}\right)\tilde{\delta}_1\alpha_i - \delta_1\!\left(\frac{\partial\bfL}{\partial\alpha_i}\right)\tilde{\delta}_2\alpha_i\right],
\end{equation}
which is generically nonzero\footnote{Exceptions can occur in special cases [see Supplemental Material (SM), Sec.~S1~\cite{SupplementalMaterial}]: for fixed-$\Lambda$ Schwarzschild--AdS with variable $G$, $\dd\tilde{\bfomega}=0$ holds whenever the volume form $\bfeps$ is independent of the black hole parameters ($\delta_n\bfeps = 0$, as in standard $(t,r,\theta,\varphi)$ coordinates), and fails otherwise, e.g., after rescaling coordinates by black hole parameters, or with general perturbations, rotation, or matter/higher-curvature couplings. Nevertheless, the charge obstructions persist.}.

This failure of closure is a physical obstruction: because different Cauchy slices describe the same physical history, a consistent Hamiltonian description requires $\tilde{\Omega}_\Sigma \equiv \int_\Sigma\tilde{\bfomega}$ to be slice-independent~\cite{LeeWald1990,HarlowWu2020}. Yet even with vanishing presymplectic flux through the spatial boundary, Stokes' theorem gives
$\tilde{\Omega}_{\Sigma_2}
-\tilde{\Omega}_{\Sigma_1}
=\int_{\mathcal U}\dd\tilde{\bfomega}$
(where $\mathcal U$ is the spacetime region
between two Cauchy slices
$\Sigma_1$ and $\Sigma_2$), which is generically nonzero. Moreover, since $\dd^2=0$, no $(D-2)$-form corner improvement $\bfTheta\to\bfTheta-\dd\bfC$ can cure this bulk non-closure.

Even if one sets aside presymplectic non-closure and attempts to build charges from Noether currents, two further obstructions follow. For simplicity, consider a theory without gauge fields but with a fixed Killing vector $\xi$ ($\tilde{\delta}\xi = 0$). Since $\lie_\xi\alpha_i = 0$ and $\lie_\xi\bfL = \dd(\xi\cdot\bfL)$, the Noether current $\bfJ_\xi \equiv \bfTheta[\Phi;\lie_\xi\Phi;\alpha] - \xi\cdot\bfL$ is closed on shell and admits a Noether charge $(D-2)$-form $\bfQ_\xi$ via $\bfJ_\xi = \dd\bfQ_\xi$. For an extended on-shell variation ($\tilde{\delta}\bfE^\Phi = 0$) around a symmetric solution ($\lie_\xi\Phi = 0$)~\cite{XiaoTianLiu2024}, the extended surface-charge $(D-2)$-form $\tilde{\bfk}_\xi \equiv \tilde{\delta}\bfQ_\xi[\Phi; \alpha] - \xi\cdot\bfTheta[\Phi; \delta\Phi; \alpha]$ (reducing to $\bfk_\xi$ at $\tilde{\delta}\alpha_i = 0$) satisfies (see SM, Sec.~S2~\cite{SupplementalMaterial})
\begin{equation}\label{eqfunda}
\dd\tilde{\bfk}_\xi = -\xi\cdot\sum_i \frac{\partial\bfL(\Phi; \alpha)}{\partial\alpha_i}\,\tilde{\delta}\alpha_i.
\end{equation}
In ordinary CPS ($\tilde{\delta}\alpha_i = 0$), $\dd\bfk_\xi = 0$ ensures that $\int_{\mathbb{S}}\bfk_\xi$ is independent of the enclosing codimension-$2$ surface $\mathbb{S}$ and, when integrable, defines the Hamiltonian charge via $\delta H_\xi = \int_{\mathbb{S}}\bfk_\xi$.

When $\tilde{\delta}\alpha_i \neq 0$, both properties
can fail. (i)~\emph{Surface dependence.}
By Eq.~\eqref{eqfunda}, $\dd\tilde{\bfk}_\xi$ is
generically nonzero, so $\int_\mathbb{S}\tilde{\bfk}_\xi$
depends on the choice of the enclosing surface $\mathbb{S}$.
For example, in Schwarzschild--AdS with variable $\Lambda$,
the integral $\int_{\mathbb{S}_r}\tilde{\bfk}_{\partial_t}$ over a sphere $\mathbb{S}_r$ of radius $r$ diverges as
$r\to\infty$, necessitating a regularization prescription such as pure-AdS
subtraction~\cite{XiaoTianLiu2024}.
(ii)~\emph{Loss of integrability.} Even on a
fixed surface $\mathbb{S}$, the existence of a Hamiltonian
charge $H_\xi$ satisfying
$\tilde{\delta}H_\xi=\int_\mathbb{S}\tilde{\bfk}_\xi$
requires any two commuting extended variations
$\tilde{\delta}_1$ and $\tilde{\delta}_2$ to obey the integrability condition
\begin{equation}
\tilde{\delta}_1
\int_\mathbb{S}\tilde{\bfk}_\xi[\tilde{\delta}_2]
-\tilde{\delta}_2
\int_\mathbb{S}\tilde{\bfk}_\xi[\tilde{\delta}_1]
=
-\int_\mathbb{S}\xi\cdot\tilde{\bfomega}
(\Phi;\tilde{\delta}_1,\tilde{\delta}_2)
=0.
\label{eq:extended_integrability}
\end{equation}
Direct coupling variation can violate this condition even after background subtraction, rendering the surface-charge variation non-integrable.

For instance, in Kerr--AdS (spin parameter $a$) with variable $\Lambda$ [with $P \equiv -\Lambda/(8\pi G)$ at fixed Newton's constant $G$]~\cite{XiaoTianLiu2024}, the AdS-subtracted time-translation integral yields $\tilde{\delta}M - \frac{4\pi G}{3}Ma^2\tilde{\delta}P$, which is manifestly non-integrable: without borrowing $M$ beforehand from the fixed-$\Lambda$ theory, one cannot uniquely separate the Hamiltonian mass from a putative pressure--volume work term. Similarly, in the variable-$G$ framework of Ref.~\cite{ChenWuXu2025}, integrating over a finite sphere $\mathbb{S}_r$ gives $\tilde{\delta}M + \frac{M}{2G}\tilde{\delta}G + \frac{\Lambda r^3}{6G^2}\tilde{\delta}G$ for Schwarzschild--AdS, which is likewise non-integrable. Even in special cases where one obstruction vanishes, another persists (see SM, Sec.~S3~\cite{SupplementalMaterial}).

The physical consequence of violating integrability 
is particularly transparent for vacuum Schwarzschild
black holes with variable $G$, where
$\tilde{\beta}_{\partial_t}\equiv\int_{\mathbb{S}_r}\tilde{\bfk}_{\partial_t}
=\tilde{\delta}M+\frac{M}{2G}\tilde{\delta}G$.
Consider two paths $\Gamma_1$ and $\Gamma_2$ connecting $(M_1,G_1)$ and
$(M_2,G_2)$, with $\Gamma_1$ varying $M$ first
and then $G$, and $\Gamma_2$ reversing this order. These two paths yield unequal energy differences~(see SM, Sec.~S4~\cite{SupplementalMaterial}):
\begin{equation}
\int_{\Gamma_1}\tilde{\beta}_{\partial_t}
-\int_{\Gamma_2}\tilde{\beta}_{\partial_t}
=\frac{M_2-M_1}{2}\ln\frac{G_2}{G_1}.
\end{equation}
This path dependence precludes identifying $\tilde{\beta}_{\partial_t}$ with the differential of a thermodynamic
state function.

In summary, on-shell presymplectic-current closure, surface independence of charge variations, and their integrability are three distinct conditions, at least one of which generically fails when Lagrangian couplings are varied directly.

\section{Fixed-theory SPSM}
Avoiding these obstructions requires holding all Lagrangian couplings $\alpha$ strictly fixed ($\delta_\alpha = 0$), which sacrifices neither the Smarr relation~\cite{Toshmatov2026} nor genuine fixed-theory phase transitions. This fixed-theory framework rests on two central principles: (i)~\emph{Ordinary fixed-theory thermodynamics suffices}---in any fixed diffeomorphism-invariant theory with arbitrary dimensionful couplings, thermodynamic charges arise solely from solution parameters; and (ii)~\emph{New state variables require changing the theory}---introducing thermodynamic variables beyond a theory's solution parameters requires new dynamical fields or higher-derivative gravitational degrees of freedom whose equations of motion generate additional integration constants, defining another fixed theory. 

Guided by these two principles, we formulate black hole thermodynamics via the fixed-theory SPSM, i.e., the ordinary CPS formalism restricted to the solution families of a single fixed theory~\cite{HajianSheikhJabbari2016,GhodratiHajianSetare2016}. For a fixed Lagrangian $\bfL(\Phi;\alpha)$, consider a family of stationary solutions $\Phi(x; p^{I})$ labeled by integration constants $p^I$, which serve as coordinates on the solution phase space $\mathcal{S} \subset \mathcal{F}$. Because every point of $\mathcal{S}$ solves the \emph{same} fixed field equations, any parametric variation $\hat{\delta}\Phi = (\partial\Phi/\partial p^{I})\,\delta p^{I}$ obeys $\delta\bfE^\Phi[\hat{\delta}\Phi] = 0$ automatically and is a particular on-shell CPS variation.

Pulling the field-space exterior derivative $\delta$~\cite{LeeWald1990,HarlowWu2020} back onto $\mathcal{S}$ defines the exterior derivative $\widetilde{\dd}$ on $\mathcal{S}$ ($\widetilde{\dd}^2 = 0$), acting as $\widetilde{\dd}\Phi = (\partial\Phi/\partial p^{I})\,\widetilde{\dd}p^{I}$. All standard CPS forms ($\bfTheta$, $\bfQ_{\xi}$, $\bfk_{\xi}$, $\bfomega$) and conservation laws ($\dd\bfomega = 0$, $\dd\bfk_{\xi} = 0$) then apply directly on $\mathcal{S}$ upon replacing $\delta\Phi$ with $\widetilde{\dd}\Phi$~\cite{HajianSheikhJabbariTekin2022} (see SM, Sec.~S5~\cite{SupplementalMaterial}).

For any exact symmetry generator $\eta = \{\xi, \lambda\}$ (${\delta}_\eta\Phi = 0$, combining a Killing vector $\xi$ with any internal gauge parameter $\lambda$~\cite{HajianSheikhJabbari2016}), which may itself depend on $p^{I}$, the adjusted surface-charge variation defines a one-form on $\mathcal{S}$~\cite{Barnich:2007bf,HajianSheikhJabbari2016},
\begin{equation}\label{eq:charge_one_form_definition}
\beta_\eta \equiv \int_\mathbb{S} \bfk_\eta[\Phi; \widetilde{\dd}\Phi]
= \int_\mathbb{S} \!\left(\widetilde{\dd}\bfQ_\eta - \bfQ_{\widetilde{\dd}\eta} - \xi\cdot\bfTheta[\Phi; \widetilde{\dd}\Phi]\right),
\end{equation}
where $\dd\bfk_\eta = 0$ guarantees independence of the enclosing codimension-$2$ surface $\mathbb{S}$, and $-\bfQ_{\widetilde{\dd}\eta}$ subtracts the explicit parameter variation of $\eta$. As proved in SM, Sec.~S5~\cite{SupplementalMaterial}, a conserved Hamiltonian charge $H_\eta$ on $\mathcal{S}$ satisfying $\widetilde{\dd}H_\eta = \beta_\eta$ exists locally if and only if $\beta_\eta$ obeys the integrability condition
\begin{equation}\label{eq:SPS_integrability}
\widetilde{\dd}\beta_\eta = 0.
\end{equation}

Because the $-\bfQ_{\widetilde{\dd}\eta}$ term in Eq.~\eqref{eq:charge_one_form_definition} cancels parameter derivatives of spacetime-constant prefactors, $\beta_\eta$ is algebraically linear over spacetime-constant coefficients $c_i(p)$ on $\mathcal{S}$~\cite{HajianSheikhJabbari2016}:
\begin{equation}\label{eqrelation}
\eta = \sum_i c_i\,\eta_i \quad \Longrightarrow \quad \beta_\eta = \sum_i c_i\,\beta_{\eta_i}.
\end{equation}
When $\beta_\eta$ and all $\beta_{\eta_i}$ are integrable ($\beta_\eta = \widetilde{\dd}H_\eta$, $\beta_{\eta_i} = \widetilde{\dd}H_{\eta_i}$), Eq.~\eqref{eqrelation} directly yields $\widetilde{\dd}H_\eta = \sum_i c_i\,\widetilde{\dd}H_{\eta_i}$ on $\mathcal{S}$, which is the first law. For instance, for a static, uncharged, nonextremal black hole, $\eta_M = \{\partial_t, 0\}$ and $\eta_S = \frac{2\pi}{\kappa_h}\eta_M$ generate mass $M$ and entropy $S$ (with varying surface gravity $\kappa_h \neq 0$, so $\bfQ_{\widetilde{\dd}\eta_S} \neq 0$), and Eq.~\eqref{eqrelation} immediately gives $\widetilde{\dd}M = \frac{\kappa_h}{2\pi}\widetilde{\dd}S$.

Meanwhile, in ordinary CPS, integrating the Noether identity $\dd\bfQ_{\eta_h} = -\xi_h\cdot\bfL$ for the exact horizon symmetry $\eta_h = \{\xi_h, \lambda_h\}$ over a spacelike hypersurface $\Sigma$ connecting the horizon cross section $\mathbb{S}_h$ and an enclosing surface $\mathbb{S}_r$ yields the Smarr relation~\cite{IyerWald1994,KastorRayTraschen2009,XiaoTianLiu2024}
\begin{equation}\label{eqSmarr}
\int_{\mathbb{S}_r} \bfQ_{\eta_h} - \int_{\mathbb{S}_h} \bfQ_{\eta_h} = -\int_{\Sigma} \xi_h \cdot \bfL.
\end{equation}
On $\mathcal{S}$, Eq.~\eqref{eqSmarr} holds at every point without any coupling variation. Crucially, Eq.~\eqref{eqSmarr} is an independent on-shell identity rather than a consequence of the first law: it follows solely from diffeomorphism (and gauge) invariance and the fixed-$\alpha$ field equations, and thus holds for arbitrary dimensionful couplings.

\section{The Schwarzschild--AdS black hole}
We first illustrate our fixed-theory SPSM in 4D Einstein gravity with a cosmological constant $\Lambda < 0$ and Newton's constant $G$ held strictly fixed ($\widetilde{\dd}G = \widetilde{\dd}\Lambda = 0$), described by $\bfL = \frac{1}{16\pi G}(R - 2\Lambda)\bfeps$, where $\bfeps$ is the spacetime volume form. Solving $G_{\mu\nu} + \Lambda g_{\mu\nu} = 0$ yields the static, spherically symmetric Schwarzschild--AdS family
\begin{equation}\label{eq:Schw_metric}
\dd s^2 = -f(r)\,\dd t^2 + \frac{\dd r^2}{f(r)} + r^2\,\dd\Omega_2^2, \qquad
f(r) = 1 + \frac{C}{r} - \frac{\Lambda}{3}r^2.
\end{equation}
Crucially, because $G$ and $\Lambda$ are fixed, the integration constant $C$ is the \emph{sole} coordinate on the one-dimensional solution phase space $\mathcal{S} = \{C\}$, so $\widetilde{\dd}f(r) = \frac{1}{r}\widetilde{\dd}C$ carries no $\Lambda$-variation. Moreover, since the cosmological term involves no derivatives of $g_{\mu\nu}$, the CPS symplectic potential and Noether charge take the standard Einstein--Hilbert form
\begin{equation}\label{eq:Theta_Q_EH}
\bfTheta = \frac{1}{16\pi G}\left(\nabla_\nu h^{\mu\nu} - \nabla^\mu h\right)\bfeps_\mu, \qquad
\bfQ_\xi = -\frac{1}{16\pi G}\,\bfeps_{\mu\nu}\nabla^\mu\xi^\nu,
\end{equation}
where $h_{\mu\nu} = \widetilde{\dd}g_{\mu\nu}$ on $\mathcal{S}$ (with indices raised and traced using $g^{\mu\nu}$), $\bfeps_\mu \equiv \partial_\mu\cdot\bfeps$, and $\bfeps_{\mu\nu} \equiv \partial_\nu\cdot\bfeps_\mu$.

With no gauge fields, the mass generator $\eta_M = \{\partial_t, 0\}$ is a parameter-independent exact symmetry ($\widetilde{\dd}\eta_M = 0$, so $\bfQ_{\widetilde{\dd}\eta_M} = 0$), reducing Eq.~\eqref{eq:charge_one_form_definition} on any sphere $\mathbb{S}_r$ to
\begin{equation}\label{eq:Schw_dM}
\beta_{\eta_M} = \int_{\mathbb{S}_r}\!\left(\widetilde{\dd}\bfQ_{\partial_t} - \partial_t\cdot\bfTheta\right)
= -\frac{r}{2G}\widetilde{\dd}f 
= \widetilde{\dd}\!\left(-\frac{C}{2G}\right).
\end{equation}
Thus $\beta_{\eta_M}$ is manifestly integrable ($\widetilde{\dd}\beta_{\eta_M} = 0$) and identifies the canonical mass $M \equiv H_{\eta_M} = -\frac{C}{2G}$,\footnote{In natural units $G=1$, this Hamiltonian charge takes the same form as that of nonsingular black holes in 2D dilaton gravity found in our previous work~\cite{YuZhong2026}.} recovering $f(r) = 1 - \frac{2GM}{r} - \frac{\Lambda}{3}r^2$.

For $C < 0$, the Killing horizon at $r_h > 0$ satisfies $f(r_h) = 0$, i.e., $C = -r_h(1 - \frac{\Lambda}{3}r_h^2)$ or $M = \frac{r_h}{2G}(1 - \frac{\Lambda}{3}r_h^2)$, with surface gravity $\kappa_h = \frac{1}{2}f'(r_h) = \frac{1 - \Lambda r_h^2}{2r_h}$ and Hawking temperature $T_H = \frac{\kappa_h}{2\pi} = \frac{1 - \Lambda r_h^2}{4\pi r_h}$. For the entropy generator $\eta_S = \frac{2\pi}{\kappa_h}\eta_M$~\cite{HajianSheikhJabbari2016}, since $\kappa_h$ is spacetime-constant, $\bfQ_{\eta_S} = \frac{2\pi}{\kappa_h}\bfQ_{\eta_M}$ and $\bfQ_{\widetilde{\dd}\eta_S} = \widetilde{\dd}\!\left(\frac{2\pi}{\kappa_h}\right)\bfQ_{\eta_M}$. Substituting both into Eq.~\eqref{eq:charge_one_form_definition} cancels the $\widetilde{\dd}\!\left(\frac{2\pi}{\kappa_h}\right)\bfQ_{\eta_M}$ terms identically and gives $\beta_{\eta_S} = \frac{2\pi}{\kappa_h}\beta_{\eta_M} = -\frac{\pi}{G\kappa_h}\widetilde{\dd}C$. Differentiating the horizon condition on $\mathcal{S}$ at fixed $\Lambda$ ($\widetilde{\dd}\Lambda = 0$) yields $\widetilde{\dd}C = -(1 - \Lambda r_h^2)\widetilde{\dd}r_h = -2r_h\kappa_h\,\widetilde{\dd}r_h$, so $\kappa_h$ cancels and we obtain
\begin{equation}
\beta_{\eta_S} = \frac{2\pi r_h}{G}\widetilde{\dd}r_h = \widetilde{\dd}\!\left(\frac{\pi r_h^2}{G}\right) = \widetilde{\dd}S,
\end{equation}
recovering the Bekenstein--Hawking entropy $S = \frac{\pi r_h^2}{G} = \frac{A}{4G}$ for horizon area $A = 4\pi r_h^2$. Alternatively, Eq.~\eqref{eqrelation} directly gives $\beta_{\eta_S} = \frac{2\pi}{\kappa_h}\beta_{\eta_M} = -\frac{\pi}{G\kappa_h}\widetilde{\dd}C=\widetilde{\dd}\!\left(\frac{\pi r_h^2}{G}\right)$, and we recover the area law.

Hence Schwarzschild--AdS obeys the unmodified first law $\widetilde{\dd}M = T_H\,\widetilde{\dd}S$ in the fixed-$\{\Lambda,G\}$ theory, with no $V\,\dd P$ work term for a thermodynamic pressure $P$ and conjugate volume $V$. By our second principle, introducing such a variable $P$ requires adding a new dynamical field (e.g., via a 3-form gauge field~\cite{HenneauxTeitelboim1984} or a top form~\cite{Chernyavsky:2017xwm}), which defines a different fixed theory and is unnecessary for fixed-$\Lambda$ thermodynamics.

Crucially, holding $\Lambda$ fixed also preserves the Smarr relation~\cite{KastorRayTraschen2009,Komar1959}. On any solution of $R_{\mu\nu} = \Lambda g_{\mu\nu}$, we have $R = 4\Lambda$ and hence $\bfL = \frac{\Lambda}{8\pi G}\bfeps$ on shell. Evaluating Eq.~\eqref{eqSmarr} on an enclosing sphere $\mathbb{S}_r$ of arbitrary finite radius $r > r_h$ gives
\begin{align}
\int_{\mathbb{S}_r}\bfQ_{\partial_t} &= \frac{M}{2} - \frac{\Lambda}{6G}r^3, \quad
\int_{\mathbb{S}_h}\bfQ_{\partial_t} = T_H S, \\
-\frac{\Lambda}{8\pi G}\int_{\Sigma}\partial_t\cdot\bfeps &= -\frac{\Lambda}{6G}\left(r^3 - r_h^3\right).
\end{align}
In Eq.~\eqref{eqSmarr}, the $-\frac{\Lambda}{6G}r^3$ terms cancel identically at any finite $r$, yielding the Smarr relation
\begin{equation}\label{eq:SAdS_Smarr}
M = 2T_H S + \frac{\Lambda r_h^3}{3G}
\end{equation}
purely within the fixed-$\Lambda$ theory. More generally, whenever $M$ depends nontrivially on fixed dimensionful couplings, the Smarr relation is deformed away from a pure relation among conserved charges: here $+\frac{\Lambda r_h^3}{3G}$ arises directly from the fixed-$\Lambda$ bulk integral $-\int_{\Sigma} \partial_t\cdot\bfL$ in Eq.~\eqref{eqSmarr} (equivalently, from $-2\Lambda(\partial M/\partial\Lambda)_S$ via Euler's theorem at fixed $G$). Defining $P \equiv -\frac{\Lambda}{8\pi G}$ and $V \equiv \frac{4\pi}{3}r_h^3$ recasts Eq.~\eqref{eq:SAdS_Smarr} into the familiar form $M = 2T_H S - 2PV$, but this is merely an algebraic relabeling of a fixed-coupling bulk scaling term, not evidence that Schwarzschild--AdS black holes possess a variable thermodynamic pressure or conjugate volume. 

This distinction also clarifies the volume mismatch
reported by Xiao et al.~\cite{XiaoTianLiu2024}.
For Kerr--AdS, varying the thermodynamic pressure
$P\equiv-\Lambda/(8\pi G)$ yields
$V_{\rm th}=V_{\rm geo}+\Delta V$, with
$\Delta V=4\pi GMa^2/3$.
The explicit $\Lambda$ dependence of the Lagrangian
yields $V_{\rm geo}$, while its implicit dependence
through the metric generates the non-integrable
boundary term $-\Delta V\,\tilde{\delta}P$ identified
above. The two volumes coincide in the
Schwarzschild--AdS limit ($a=0$).
In our fixed-theory formalism, the corresponding
scaling term persists in the Smarr relation, but the
volume mismatch does not arise since the fixed-$\Lambda$
first law defines no thermodynamic volume conjugate to $P$.

\section{The regular Bardeen model}
We now illustrate
our second central principle by coupling Einstein gravity
to NLED. The additional
dynamical field introduces an independent magnetic charge,
enlarging the solution phase space while keeping all
Lagrangian couplings fixed. The magnetic Bardeen model~\cite{Bardeen1968,AyonBeatoGarcia2000}
both exemplifies this mechanism and resolves the longstanding thermodynamic
puzzles of regular black holes~\cite{MaZhao2014,ZhangGao2018,WuWei2025}.

In its original Einstein--NLED formulation with electric potential $\bfA$ ($\bfF = \dd\bfA$), the regular Bardeen metric $f(r) = 1 - \frac{2GM r^2}{(r^2 + g^2)^{3/2}}$~\cite{AyonBeatoGarcia2000} is obtained by embedding parameters $(M, g)$ into the NLED Lagrangian. Identifying $(M, g)$ directly with the black hole mass and magnetic charge while adopting $S = A/(4G)$~\cite{Wald1993,IyerWald1994} at the event horizon $r_h$ [$f(r_h)=0$] produces \emph{two} mismatches in the first law: $T_{\rm thermo} \equiv (\partial M/\partial S)_g = (1 + g^2/r_h^2)^{3/2}T_H \neq T_H$ and $\Psi_{\rm thermo} \equiv (\partial M/\partial g)_S = 3Mg/(r_h^2 + g^2) \neq \Psi_m$ (the horizon magnetic potential derived below). The standard Smarr relation also fails. Although recent work separated the couplings from integration constants~\cite{WuWei2025}, it still varied those couplings in an extended first law. Moreover, in the $\bfA$ formulation, a magnetic monopole requires coordinate patches on the two-sphere, $\dd\bfF=0$ is an off-shell Bianchi identity rather than an equation of motion, and standard CPS yields only a vanishing electric charge $Q_e = 0$ with no symmetry generator for the magnetic charge $Q_m$. 

To resolve these issues in line with our second central principle, we introduce strictly fixed positive couplings $(M_0, g_0)$ ($\widetilde{\dd}M_0 = \widetilde{\dd}g_0 = 0$, independent of the black hole's mass and charge) and pass to a first-order dual Lagrangian $4$-form with independent $2$-form $\bfF$, NLED Lagrangian density $L(F)$, and dual magnetic $1$-form potential $\bfB$:
\begin{align}\label{eq:Bardeen_L_dual}
\bfL &= \frac{1}{16\pi G}\big[R - 4 L(F)\big]\bfeps + \frac{1}{4\pi}\bfF\wedge\dd\bfB, \nonumber\\
L(F) &= \frac{3M_0}{g_0^3}\left(\frac{\sqrt{2g_0^2 F}}{1 + \sqrt{2g_0^2 F}}\right)^{5/2},
\end{align}
where $F = \frac{1}{4}F_{\mu\nu}F^{\mu\nu}$. 
For $G=1$, Eq.~\eqref{eq:Bardeen_L_dual} is electromagnetically dual to the $D=4$, $\gamma=2$ first-order action of Toshmatov et al.~\cite{Toshmatov2026}. Varying $\bfB$, $\bfF$, and $g^{\mu\nu}$ yields the equations of motion
\begin{equation}\label{eq:Bardeen_EOMs}
\dd\bfF = 0,~
\dd\bfB = \frac{1}{G}L_F\star\bfF, ~
G_{\mu\nu} = 2\big(L_F F_{\mu\rho}F_\nu{}^\rho - g_{\mu\nu}L(F)\big),
\end{equation}
with $L_F \equiv \dd L/\dd F$ and Hodge dual $\star$. Thus, $\dd\bfF = 0$ arises as an equation of motion, $\dd\bfB = G^{-1}L_F\star\bfF$ identifies $\bfB$ as the gauge potential for the closed excitation $2$-form (automatically enforcing $\dd(L_F\star\bfF)=0$ via $\dd^2\bfB=0$), and the metric-independent $\bfF\wedge\dd\bfB$ term leaves the Einstein equations unchanged from the original Einstein--NLED formulation~\cite{AyonBeatoGarcia2000}.

For the static, spherically symmetric magnetic ansatz $\dd s^2 = -f(r)\,\dd t^2 + f(r)^{-1}\dd r^2 + r^2\,\dd\Omega_2^2$ and $\bfF = Q_m(r)\sin\theta\,\dd\theta\wedge\dd\varphi$, $\dd\bfF = 0$ enforces a constant magnetic charge $Q_m = \frac{1}{4\pi}\int_{\mathbb{S}_r}\bfF$ (hereafter taking $Q_m > 0$, as $F = Q_m^2/(2r^4)$ is even in $Q_m$). Integrating $\dd\bfB = G^{-1}L_F
\star\bfF$ yields a magnetic potential globally
defined on the exterior region without angular gauge
patches. Writing $\bfB=\Phi_B(r)\,\dd t$ in the asymptotic gauge $\Phi_B(\infty)=0$,
we obtain
\begin{equation}\label{eq:PhiB}
\Phi_B(r) = \frac{1}{G}\int_{r}^{\infty}\frac{Q_m L_F}{r'^2}\,\dd r'
= \frac{3\mathcal{M}}{2G Q_m}\left[1 - \frac{r^5}{(r^2 + b)^{5/2}}\right],
\end{equation}
where $\mathcal{M}(Q_m) \equiv M_0(Q_m/g_0)^{3/2}$ and $b(Q_m) \equiv g_0 Q_m$. Integrating the Einstein equations then gives
\begin{equation}\label{eqbardeenf}
f(r) = 1 + \frac{C}{r} - \frac{2\mathcal{M}r^2}{(r^2 + b)^{3/2}},
\end{equation}
with a second integration constant $C$. The NLED sector thus supplies an additional integration
constant $Q_m$, enlarging
$\mathcal S$ to $\mathcal S=\{C,Q_m\}$ at fixed $(G,M_0,g_0)$.

From Eq.~\eqref{eq:Bardeen_L_dual}, the symplectic potential and Noether charge for an exact symmetry $\eta = \{\xi, \lambda\}$ ($\delta_\eta\bfB = \lie_\xi\bfB + \dd\lambda = 0$) are
\begin{align}
\bfTheta &= \frac{1}{16\pi G}\left(\nabla_\nu h^{\mu\nu} - \nabla^\mu h\right)\bfeps_\mu + \frac{1}{4\pi}\bfF\wedge\widetilde{\dd}\bfB, \label{eqsymp}\\
\bfQ_{\eta} &= -\frac{1}{16\pi G}\,\bfeps_{\mu\nu}\nabla^\mu\xi^\nu + \frac{1}{4\pi}\left(\xi\cdot\bfB + \lambda\right)\bfF. \label{eqnoether}
\end{align}
In the asymptotic gauge $\Phi_B(\infty) = 0$, the gauge-covariant generators for mass, magnetic charge, and entropy are $\eta_M = \{\partial_t, 0\}$, $\eta_{Q_m} = \{0, 1\}$, and $\eta_S = \frac{2\pi}{\kappa_h}\{\partial_t, -\Psi_m\} = \frac{2\pi}{\kappa_h}(\eta_M - \Psi_m\eta_{Q_m})$~\cite{HajianSheikhJabbari2016,HajianSheikhJabbariTekin2022}, where $\kappa_h = \frac{1}{2}f'(r_h)$ at the outer horizon $r_h$ [$f(r_h) = 0$] and $\Psi_m \equiv \Phi_B(r_h)$. When Eq.~\eqref{eq:charge_one_form_definition} is evaluated on any enclosing sphere $\mathbb{S}_r$, the $(\widetilde{\dd}\Phi_B)\bfF$ terms cancel between the $\bfB$-sector contributions $\widetilde{\dd}\bfQ_{\eta_M}^B$ and $\partial_t\cdot\bfTheta^B$, and all $r$-dependence cancels via Eqs.~\eqref{eq:PhiB}--\eqref{eqbardeenf}, leaving
\begin{align}
\beta_{\eta_M} &= -\frac{r}{2G}\widetilde{\dd}f(r) + \Phi_B(r)\,\widetilde{\dd}Q_m = \widetilde{\dd}\!\left(-\frac{C}{2G} + \frac{\mathcal{M}}{G}\right), \label{eqetam}\\
\beta_{\eta_{Q_m}} &= \frac{1}{4\pi}\int_{\mathbb{S}_r}\widetilde{\dd}\bfF = \widetilde{\dd}Q_m. \label{eqq}
\end{align}
Both are manifestly integrable, fixing the mass $M = -\frac{C}{2G} + \frac{M_0}{G}(Q_m/g_0)^{3/2}$ and reproducing $Q_m$ from its symmetry generator. Thus $M_0$ and $g_0$ remain fixed Lagrangian couplings rather than black hole charges, whereas $Q_m$ is a genuine conserved charge.

Since $\kappa_h$ and $\Psi_m$ are spacetime constants, Eq.~\eqref{eqrelation} yields $\beta_{\eta_S} = \frac{2\pi}{\kappa_h}(\beta_{\eta_M} - \Psi_m\beta_{\eta_{Q_m}})$, and differentiating $f(r_h) = 0$ simplifies this directly to $\beta_{\eta_S} = \widetilde{\dd}\!\left(\frac{\pi r_h^2}{G}\right) = \widetilde{\dd}\!\left(\frac{A}{4G}\right)$, recovering the entropy charge $S = \frac{A}{4G}$ and the unmodified fixed-theory first law
\begin{equation}\label{eq:Bardeen_firstlaw}
\widetilde{\dd}M = T_H\,\widetilde{\dd}S + \Psi_m\,\widetilde{\dd}Q_m,
\end{equation}
which holds throughout
the two-dimensional family of nonextremal black holes. On this family,
$S$ and $Q_m$ are independent state variables, and direct
differentiation confirms that both thermodynamic
mismatches vanish identically,
$T_{\rm thermo}=T_H$ and
$\Psi_{\rm thermo}=\Psi_m$
(see SM, Sec.~S6~\cite{SupplementalMaterial}).

Near $r=0$, Eq.~\eqref{eqbardeenf} expands as
$f(r)=1+C/r-2M_0r^2/g_0^3+O(r^4)$, so geometric
regularity requires $C=0$. The nonextremal regular
Bardeen black holes thus constitute a one-dimensional
subfamily of $\mathcal{S}$ characterized by
$C=0$ and $Q_m>3\sqrt{3}g_0^2/(4M_0)$, with equality
corresponding to extremality~\cite{WuWei2025,HuangRao2025}.

Crucially, restricting the general first law~\eqref{eq:Bardeen_firstlaw} to $C=0$ still admits variations toward neighboring
singular solutions; staying within the regular subfamily additionally requires $\widetilde{\dd}C=0$. With the regular mass $M_{\rm reg} \equiv\frac{M_0}{G}(Q_m/g_0)^{3/2}$, pulling back Eq.~\eqref{eq:Bardeen_firstlaw} to this
regular subfamily yields
\begin{equation}\label{eq:Bardeen_regular_firstlaw}
\frac{\dd M_{\rm reg}}{\dd Q_m}
=\frac{3M_{\rm reg}}{2Q_m}
=T_H\frac{\dd S_{\rm reg}}{\dd Q_m}+\Psi_m,
\end{equation}
where $S_{\rm reg}=\pi r_h^2(Q_m)/G$.
Regularity thus constrains the admissible variations while preserving the standard first law, $T_H$, Bekenstein--Hawking entropy, and $\Psi_m$, without varying couplings or adding ad hoc corrections. Notably, $M_{\rm reg}$ reduces to $M_0/G$ only at the single point $Q_m = g_0$, clarifying how identifying $(M,Q_m)$ with the fixed couplings $(M_0,g_0)$ produced the traditional mismatches.

More importantly, for Bardeen black holes,
regularity uniquely determines the black hole state, and hence the mass, entropy, and Hawking temperature at fixed
$Q_m$, excluding canonical (fixed-$Q_m$) transitions between
distinct regular solutions while leaving open regular--singular transitions within
the full solution space, which we explore in forthcoming work. 

Finally, for any black hole solution (singular or regular), we obtain the Smarr relation~\eqref{eqSmarr} for $\eta_h = \{\partial_t, -\Psi_m\}$ on any sphere $\mathbb{S}_r$ ($r > r_h$). Using $R = 8(L(F) - FL_F)$ and $\frac{1}{4\pi}\bfF\wedge\dd\bfB = \frac{1}{2\pi G}F L_F\,\bfeps$, Eq.~\eqref{eq:Bardeen_L_dual} simplifies on shell to $\bfL = \frac{1}{4\pi G} L(F)\,\bfeps$, giving $\int_{\mathbb{S}_h}\bfQ_{\eta_h} = T_H S$ and
\begin{align}
\int_{\mathbb{S}_r}\bfQ_{\eta_h} &= \frac{M}{2} - \Psi_m Q_m + \frac{\mathcal{M}}{G}\left[1 - \frac{r^3}{(r^2 + b)^{3/2}}\right], \nonumber\\
-\int_{\Sigma}\partial_t\cdot\bfL &= -\frac{\mathcal{M}}{G}\left[\frac{r^3}{(r^2 + b)^{3/2}} - \frac{r_h^3}{(r_h^2 + b)^{3/2}}\right].
\end{align}
The $-\frac{\mathcal{M} r^3}{G(r^2+b)^{3/2}}$ terms cancel identically at any finite $r$, yielding the Smarr formula
\begin{align}\label{eq:Bardeen_Smarr}
M &= 2T_H S + \Psi_m Q_m + \Delta_{\rm NLED}, \nonumber\\
\Delta_{\rm NLED} &= \frac{\mathcal{M}}{2G}\left[\frac{r_h^3(r_h^2 + 4b)}{(r_h^2 + b)^{5/2}} - 1\right].
\end{align}
Geometrically, with $\Sigma_\infty \equiv \lim_{r\to\infty}\Sigma$, $\Delta_{\rm NLED} = \frac{1}{2}\int_{\Sigma_\infty} T^\mu{}_\mu\,\partial_t\cdot\bfeps$ is the exterior stress-trace integral of 4D Einstein--NLED black holes~\cite{Rasheed1997,Breton2005,GulinSmolic2018,BokulicJuricSmolic2021}, arising because $T^\mu{}_\mu = \frac{1}{\pi G}(F L_F - L(F)) \neq 0$. By dimensional homogeneity $M(\sigma^2 S, \sigma Q_m; \sigma M_0, \sigma g_0) = \sigma M$ at fixed $G$, Euler's theorem gives
\begin{equation}\label{eq:Delta_Euler}
\Delta_{\rm NLED} = M_0\left(\frac{\partial M}{\partial M_0}\right)_{S,Q_m,g_0} + g_0\left(\frac{\partial M}{\partial g_0}\right)_{S,Q_m,M_0},
\end{equation}
matching the coupling-conjugate terms of extended thermodynamics~\cite{ZhangGao2018,WuWei2025}.

This reflects dimensional analysis rather than coupling thermodynamics: rescaling the unit of length passively rescales every dimensionful parameter, including fixed couplings $(\Lambda, M_0, g_0)$, so $-2PV$ and $\Delta_{\rm NLED}$ record bulk stress-trace contributions on a \emph{single} solution rather than physical variations between solutions ($\widetilde{\dd}\alpha_i = 0$).

\section{Conclusion}
We have shown that the coupling constant problem stems from conflating active state variations with passive dimensional scaling, and that direct coupling variation generically violates presymplectic-current conservation while breaking surface independence or integrability of charge variations. Holding all couplings fixed within the SPSM avoids these obstructions and, when $\widetilde{\dd}\beta_\eta = 0$, yields conserved charges obeying the standard first law, while the on-shell Noether identity independently preserves the Smarr relation, including bulk coupling terms such as $-2PV$ and $\Delta_{\rm NLED}$.

The Bardeen model further illustrates how dynamical
fields and regularity conditions determine the dimension
of the thermodynamic state space. Introducing NLED supplies an independent magnetic charge
$Q_m$, enlarging the solution space to a two-parameter
family on which $S=A/(4G)$, $T_{\rm thermo}=T_H$,
and $\Psi_{\rm thermo}=\Psi_m$ hold identically.
Geometric regularity selects the one-dimensional
subfamily $C=0$ ($\widetilde{\dd}C=0$), constraining
the thermodynamic variations while preserving the
standard first law and its physical conjugate quantities. 

By restricting admissible state variations, the
fixed-theory SPSM can yield qualitatively different
phase structures from those inferred by varying
Lagrangian couplings. For regular Bardeen black holes, fixing $Q_m$ uniquely determines the
black hole state, precluding a canonical (fixed-$Q_m$) phase transition between
small and large regular black holes. This calls for
a reassessment of whether previously reported black
hole phase transitions and critical phenomena survive fixed-theory constraints. More constructively, realizing genuinely new phase-transition control parameters requires extending a theory's dynamical content to supply additional integration constants rather than varying couplings.

These principles also apply to rotating black holes
and theories with higher-curvature or additional matter
couplings. Black hole thermodynamics, like ordinary
thermodynamics, compares equilibrium states of a single
fixed theory.

\section*{Acknowledgments}
This work was supported by the National Natural Science Foundation of China
(Grant No.~12675076 and No.~12175169).


\clearpage
\onecolumn
\begin{center}
  \Large\bfseries Supplemental Material to\\[4pt]
  ``Resolving the Coupling Constant Problem in Black Hole Thermodynamics''
\end{center}
\vspace{0.5em}
\noindent
This Supplemental Material contains six sections (Secs.~S1--S6) accompanying the main text.
\vspace{0.5em}

\setcounter{section}{0}
\renewcommand{\thesection}{S\arabic{section}}
\setcounter{equation}{0}
\renewcommand{\theequation}{S\arabic{equation}}

\section{Schwarzschild--AdS with Variable \texorpdfstring{$G$}{G} (Fixed \texorpdfstring{$\Lambda$}{Lambda})}
\label{app:SAdS_varG}

Consider 4D Einstein gravity with a fixed cosmological constant
$\Lambda<0$ and variable Newton's constant $G$~\cite{ChenWuXu2025},
described by
\begin{equation}
\bfL = \frac{1}{16\pi G}(R-2\Lambda)\bfeps.
\end{equation}
Since the field equations and their linearized counterparts imply
$R=4\Lambda$ and $\delta_{n} R=0$ ($n = 1, 2$), respectively, we have
\begin{equation}
\delta_{n}\!\left(\frac{\partial\bfL}{\partial G}\right)
= -\frac{\Lambda}{8\pi G^2}\delta_{n}\bfeps.
\end{equation}
Equation~\eqref{eq:d_omega_tilde} of the main text therefore gives
\begin{equation}
\dd\tilde{\bfomega}
= \frac{\Lambda}{8\pi G^2}
\left(
\delta_1\bfeps\,\tilde{\delta}_2G
-\delta_2\bfeps\,\tilde{\delta}_1G
\right).
\end{equation}

For the Schwarzschild--AdS family with
$f(r)=1-2GM/r-\Lambda r^2/3$, the volume element
$\sqrt{-g}=r^2\sin\theta$ is independent of both $M$ and $G$
in standard $(t,r,\theta,\varphi)$ coordinates. Hence $\delta_{n}\bfeps=0$ for all
parametric variations along $(M,G)$, yielding
\begin{equation}
\dd\tilde{\bfomega}=0.
\end{equation}
The extended presymplectic current is thus conserved on this
two-parameter solution family whenever the volume form $\bfeps$ is independent of $(M,G)$ ($\delta_n\bfeps = 0$, as in standard $(t,r,\theta,\varphi)$ coordinates). The same cancellation occurs for variable-$\Lambda$ Schwarzschild--AdS~\cite{XiaoTianLiu2024}, and vacuum Einstein solutions ($R = 0$) likewise yield $\dd\tilde{\bfomega} = 0$. Conversely, whenever $\bfeps$ depends on the black hole parameters---for example, after rescaling the radial coordinate by the horizon radius, $r = r_h(M,G)\,\rho$ (at fixed $\rho$)---we have $\delta_n\bfeps \neq 0$ and hence $\dd\tilde{\bfomega} \neq 0$. Likewise, general on-shell perturbations ($\delta_n\bfeps \neq 0$), rotation (Kerr--AdS), or matter and higher-curvature couplings generically restore $\dd\tilde{\bfomega} \neq 0$.

Nevertheless, both charge obstructions persist. Evaluating the
surface-charge variation on a sphere $\mathbb{S}_r$ gives~\cite{ChenWuXu2025}
\begin{equation}
\tilde{\beta}_{\partial_t}
\equiv \int_{\mathbb{S}_r}\tilde{\bfk}_{\partial_t}
= \tilde{\delta}M
+ \left(\frac{M}{2G}
+ \frac{\Lambda r^3}{6G^2}\right)\tilde{\delta}G,
\end{equation}
which depends explicitly on $r$. Moreover, this charge variation is non-integrable because it cannot be expressed as a total variation.
Thus, even when the extended presymplectic current is conserved,
the surface-charge variation remains surface-dependent and
non-integrable.

\section{Derivation of the Extended Noether Identity}
\label{app:extended_Noether}

Let $\xi^\mu$ be a fixed spacetime vector field ($\tilde{\delta}\xi^\mu = 0$). On the extended phase space, the Noether current $(D-1)$-form is
\begin{equation}
\bfJ_\xi[\Phi;\alpha] \equiv \bfTheta[\Phi;\lie_\xi\Phi;\alpha] - \xi\cdot\bfL(\Phi;\alpha).
\label{eq:SM_J_def}
\end{equation}
Because $\bfL(\Phi;\alpha)$ is diffeomorphism covariant and $\lie_\xi\alpha_i = \xi^\mu\partial_\mu\alpha_i \equiv 0$, we have $\lie_\xi\bfL = \bfE^\Phi\lie_\xi\Phi + \dd\bfTheta[\Phi;\lie_\xi\Phi;\alpha]$. Combined with Cartan's magic formula $\lie_\xi\bfL = \dd(\xi\cdot\bfL) + \xi\cdot\dd\bfL = \dd(\xi\cdot\bfL)$, this gives $\dd\bfJ_\xi = -\bfE^\Phi\lie_\xi\Phi$, so $\bfJ_\xi$ is exact on shell~\cite{LeeWald1990,IyerWald1994}:
\begin{equation}
\bfJ_\xi[\Phi;\alpha] = \dd\bfQ_\xi[\Phi;\alpha].
\label{eq:SM_J_offshell}
\end{equation}

For an extended on-shell variation $\tilde{\delta} = \delta + \delta_\alpha$ ($\bfE^\Phi = 0$, $\tilde{\delta}\bfE^\Phi = 0$), differentiating Eq.~\eqref{eq:SM_J_offshell} gives $\tilde{\delta}\bfJ_\xi = \dd(\tilde{\delta}\bfQ_\xi)$ (using $[\tilde{\delta},\dd] = 0$). Substituting $\tilde{\delta}\bfL = \dd\bfTheta[\Phi;\delta\Phi;\alpha] + \sum_i (\partial\bfL/\partial\alpha_i)\,\tilde{\delta}\alpha_i$ (on shell) into $\tilde{\delta}\bfJ_\xi$ yields
\begin{align}
&\dd\!\big(\tilde{\delta}\bfQ_\xi\big)
= \tilde{\delta}\Big(\bfTheta[\Phi;\lie_\xi\Phi;\alpha]\Big) - \xi\cdot\tilde{\delta}\bfL \nonumber\\
&= \tilde{\delta}\Big(\bfTheta[\Phi;\lie_\xi\Phi;\alpha]\Big)
- \xi\cdot\!\left(\dd\bfTheta[\Phi;\delta\Phi;\alpha] + \sum_i \frac{\partial\bfL}{\partial\alpha_i}\,\tilde{\delta}\alpha_i\right).
\end{align}
Applying Cartan's magic formula $\xi\cdot\dd\bfTheta = \lie_\xi\bfTheta - \dd(\xi\cdot\bfTheta)$ to the $\xi \cdot \dd \bfTheta[\Phi;\delta\Phi;\alpha]$ term rewrites this as
\begin{align}
\dd\!\big(\tilde{\delta}\bfQ_\xi\big)
&= \tilde{\delta}\bfTheta[\Phi;\lie_\xi\Phi;\alpha]
- \lie_\xi\bfTheta[\Phi;\delta\Phi;\alpha]\nonumber\\
&+ \dd\!\big(\xi\cdot\bfTheta[\Phi;\delta\Phi;\alpha]\big)
- \xi\cdot\sum_i \frac{\partial\bfL}{\partial\alpha_i}\,\tilde{\delta}\alpha_i.
\label{eq:SM_Cartan_step}
\end{align}
The first two terms in Eq.~\eqref{eq:SM_Cartan_step} are simply the extended presymplectic current $\tilde{\bfomega}(\Phi; \tilde{\delta}, \lie_\xi)$, which (since $[\tilde{\delta},\lie_\xi]=0$ for $\tilde{\delta}\xi^\mu=0$) is bilinear in its arguments and therefore vanishes on a Killing background ($\lie_\xi\Phi = 0$, $\lie_\xi\alpha_i = 0$):
\begin{equation}
\tilde{\bfomega}(\Phi; \tilde{\delta}, \lie_\xi)
\equiv \tilde{\delta}\Big(\bfTheta[\Phi;\lie_\xi\Phi;\alpha]\Big)
- \lie_\xi\Big(\bfTheta[\Phi;\delta\Phi;\alpha]\Big) = 0.
\end{equation}

Moving $\dd\big(\xi\cdot\bfTheta[\Phi;\delta\Phi;\alpha]\big)$ in Eq.~\eqref{eq:SM_Cartan_step} to the left-hand side immediately yields the extended Iyer--Wald identity [Eq.~\eqref{eqfunda} of the main text]:
\begin{equation}
\dd\!\Big(\tilde{\delta}\bfQ_\xi[\Phi;\alpha] - \xi\cdot\bfTheta[\Phi;\delta\Phi;\alpha]\Big)
= -\xi\cdot\sum_i \frac{\partial\bfL(\Phi;\alpha)}{\partial\alpha_i}\,\tilde{\delta}\alpha_i.
\end{equation}

\section{Special Cases and Persistence of Charge Obstructions}
\label{app:special_cases}

In this section, we illustrate that surface independence and integrability are independent properties of the surface-charge variation. We consider two special examples, each of which preserves one property but not the other.

\subsection*{1. Vacuum Schwarzschild with Variable $G$: Surface-Independent Yet Non-Integrable}

For 4D vacuum Einstein gravity with variable $G$~\cite{ChenWuXu2025}, $\bfL = \frac{1}{16\pi G}R\,\bfeps$, we have $\frac{\partial\bfL}{\partial G} = -\frac{1}{16\pi G^2}R\,\bfeps$. Because vacuum solutions and their perturbations obey $R = 0$ on shell, the right-hand side of Eq.~\eqref{eqfunda} of the main text gives $\dd\tilde{\bfk}_{\partial_t} = 0$, so $\int_{\mathbb{S}_r}\tilde{\bfk}_{\partial_t}$ is surface-independent.

Nevertheless, integrability fails. On $f(r) = 1 - \frac{2GM}{r}$ with both $M$ and $G$ varying [$\delta f = -\frac{2}{r}(G\,\tilde{\delta}M + M\,\tilde{\delta}G)$], we have $\int_{\mathbb{S}_r}\tilde{\delta}\bfQ_{\partial_t} = \frac{1}{2}\tilde{\delta}M$ and $-\int_{\mathbb{S}_r}\partial_t\cdot\bfTheta = -\frac{r^2\delta f' + 2r\delta f}{4G} = \frac{1}{2}\tilde{\delta}M + \frac{M}{2G}\tilde{\delta}G$, giving
\begin{equation}\label{eq:SM_varG_nonint}
\int_{\mathbb{S}_r}\tilde{\bfk}_{\partial_t} = \tilde{\delta}M + \frac{M}{2G}\tilde{\delta}G.
\end{equation}
This charge variation is non-integrable because it cannot be written as a total variation.

\subsection*{2. Schwarzschild--AdS with Variable $\Lambda$ (Fixed $G$): Surface-Dependent, but Integrable}

For 4D Einstein--$\Lambda$ gravity at fixed $G$ with variable $\Lambda$~\cite{XiaoTianLiu2024}, $\bfL = \frac{1}{16\pi G}(R - 2\Lambda)\bfeps$, we have $\frac{\partial\bfL}{\partial\Lambda} = -\frac{1}{8\pi G}\bfeps$. Equation~\eqref{eqfunda} of the main text is therefore not closed:
\begin{equation}\label{eq:SM_SAdS_ktilde}
\dd\tilde{\bfk}_{\partial_t} = \frac{\tilde{\delta}\Lambda}{8\pi G}\,\partial_t\cdot\bfeps \neq 0
\quad\Longrightarrow\quad
\int_{\mathbb{S}_r}\tilde{\bfk}_{\partial_t} = \tilde{\delta}M + \frac{r^3}{6G}\tilde{\delta}\Lambda.
\end{equation}

Because $\partial_t\cdot\bfeps \neq 0$ covariantly, Eq.~\eqref{eq:SM_SAdS_ktilde} breaks surface independence in every chart: $\int_{\mathbb{S}_r}\tilde{\bfk}_{\partial_t}$ depends explicitly on $r$ and diverges as $r\to\infty$. By contrast, on a sphere $\mathbb{S}_r$ of fixed radius $r$, the charge variation is integrable because $\tilde{\delta}M + \frac{r^3}{6G}\tilde{\delta}\Lambda = \tilde{\delta}\left(M + \frac{r^3}{6G}\Lambda\right)$ is a total variation. 

\section{Path Dependence of the Energy Integral for Schwarzschild Black Holes with Variable \texorpdfstring{$G$}{G}}
\label{app:path_dependence}

To illustrate the physical consequence of
non-integrability, let us explicitly compare the energy
differences obtained along two distinct paths connecting
the same initial and final black hole solutions in the
extended solution space $\{M,G\}$. From
Eq.~\eqref{eq:SM_varG_nonint}, the charge variation
associated with time translations is
\begin{equation}
\tilde{\beta}_{\partial_t}
\equiv \int_{\mathbb{S}_r}\tilde{\bfk}_{\partial_t}
=\tilde{\delta}M+\frac{M}{2G}\tilde{\delta}G.
\end{equation}
If a Hamiltonian charge $H_{\partial_t}(M,G)$ exists
such that $\tilde{\beta}_{\partial_t}=\tilde{\delta}H_{\partial_t}$,
its integrated variation between any two solutions
$q_1=(M_1,G_1)$ and $q_2=(M_2,G_2)$ must satisfy
\begin{equation}
\int_{\Gamma}\tilde{\beta}_{\partial_t}
=H_{\partial_t}(q_2)-H_{\partial_t}(q_1),
\end{equation}
independently of the path $\Gamma$ connecting them.

\textit{Path $\Gamma_1$.---}
We first vary $M$ at fixed $G=G_1$ and subsequently
vary $G$ at fixed $M=M_2$, following the path
\begin{equation}
(M_1,G_1)\longrightarrow(M_2,G_1)
\longrightarrow(M_2,G_2).
\end{equation}
Along the first segment, $\tilde{\delta}G=0$, so
$\tilde{\beta}_{\partial_t}=\tilde{\delta}M$. Along the
second segment, $\tilde{\delta}M=0$, giving
$\tilde{\beta}_{\partial_t}=\frac{M_2}{2G}\tilde{\delta}G$.
Consequently,
\begin{align}
\int_{\Gamma_1}\tilde{\beta}_{\partial_t}
&=\int_{M_1}^{M_2}\dd M
+\int_{G_1}^{G_2}\frac{M_2}{2G}\dd G \nonumber\\
&=M_2-M_1+\frac{M_2}{2}\ln\frac{G_2}{G_1}.
\end{align}

\textit{Path $\Gamma_2$.---}
Reversing the order of variations, we first vary $G$
at fixed $M=M_1$ and subsequently vary $M$ at fixed
$G=G_2$, following the path
\begin{equation}
(M_1,G_1)\longrightarrow(M_1,G_2)
\longrightarrow(M_2,G_2).
\end{equation}
The charge variation now reduces to
$\tilde{\beta}_{\partial_t}=\frac{M_1}{2G}\tilde{\delta}G$
along the first segment and
$\tilde{\beta}_{\partial_t}=\tilde{\delta}M$ along the second.
Hence,
\begin{align}
\int_{\Gamma_2}\tilde{\beta}_{\partial_t}
&=\int_{G_1}^{G_2}\frac{M_1}{2G}\dd G
+\int_{M_1}^{M_2}\dd M \nonumber\\
&=M_2-M_1+\frac{M_1}{2}\ln\frac{G_2}{G_1}.
\end{align}

Subtracting the two integrated charge variations yields
\begin{equation}
\int_{\Gamma_1}\tilde{\beta}_{\partial_t}
-\int_{\Gamma_2}\tilde{\beta}_{\partial_t}
=\frac{M_2-M_1}{2}\ln\frac{G_2}{G_1},
\end{equation}
which is nonzero whenever $M_1\neq M_2$ and
$G_1\neq G_2$. Thus, the same initial and final
black hole solutions yield unequal energy differences
depending on the order in which $M$ and $G$ are varied.
No Hamiltonian state function $H_{\partial_t}(M,G)$
can therefore satisfy
$\tilde{\delta}H_{\partial_t}=\tilde{\beta}_{\partial_t}$.

\section{Solution-Phase-Space Exterior Calculus and Proof of the Integrability Condition}
\label{app:SPS_calculus}

In standard SPSM notation~\cite{HajianSheikhJabbari2016}, a parametric variation $\hat{\delta}_X$ describes a displacement along one chosen tangent vector $X = X^{I}\partial_{I}$ ($\partial_{I} \equiv \partial/\partial p^{I}$) on $\mathcal{S}$, whereas charge integrability compares independent directions. To handle all directions simultaneously without selecting a particular vector, we introduce the exterior derivative $\widetilde{\dd} \equiv \widetilde{\dd}p^{I}\,\partial_{I}$ on $\mathcal{S}$. Thus, $\widetilde{\dd}\Phi$ is a one-form on $\mathcal S$ whose value on each tangent vector is the corresponding parametric field variation
\begin{equation}
\widetilde{\dd}\Phi = \frac{\partial\Phi}{\partial p^{I}}\,\widetilde{\dd}p^{I},
\label{eqpara}
\end{equation}
with the property $\widetilde{\dd}^2=0$.

Writing $\hat{\delta}_{I}\Phi \equiv \partial_{I}\Phi$ for the basis parametric variations ($\hat{\delta}_{I} p^{J} = \delta_{I}{}^{J}$), evaluating Eq.~\eqref{eqpara} on a chosen direction $X$ via $\widetilde{\dd}p^{I}(X) = X^{I}$ recovers $(\widetilde{\dd}\Phi)(X) = X^{I}\hat{\delta}_{I}\Phi = \hat{\delta}_X\Phi$. This fixes our notation throughout: $\dd$ is the spacetime exterior derivative, $\delta$ is a general field-space variation (with $\delta_\eta\Phi$ a symmetry transformation), and $\widetilde{\dd}$ is the exterior derivative on $\mathcal{S}$.

In the usual SPSM~\cite{HajianSheikhJabbari2016}, the charge variation associated with $\eta$ along $X$ is written as $\hat{\delta}_X H_\eta \equiv \beta_\eta(X)$, and a well-defined charge $H_\eta$ exists only if any two commuting parametric variations $\hat{\delta}_1, \hat{\delta}_2$ on $\mathcal{S}$ satisfy
\begin{equation}
\big(\hat{\delta}_1\hat{\delta}_2 - \hat{\delta}_2\hat{\delta}_1\big)H_\eta = 0.
\label{eq:integrability_on_tangent_vectors}
\end{equation}
Expanding the charge-variation one-form in coordinates as $\beta_\eta = (\beta_\eta)_{I}\,\widetilde{\dd}p^{I}$, where $(\beta_\eta)_{I} = \hat{\delta}_{I} H_\eta$, and choosing the coordinate basis variations $\hat{\delta}_1 = \hat{\delta}_{I}$ and $\hat{\delta}_2 = \hat{\delta}_{J}$ in Eq.~\eqref{eq:integrability_on_tangent_vectors} gives $\big(\hat{\delta}_{I}\hat{\delta}_{J} - \hat{\delta}_{J}\hat{\delta}_{I}\big)H_\eta = \partial_{I}(\beta_\eta)_{J} - \partial_{J}(\beta_\eta)_{I} = 0$. Since, by the definition of the exterior derivative,
\begin{equation}
\widetilde{\dd}\beta_\eta
= \frac{1}{2}\big[\partial_{I}(\beta_\eta)_{J} - \partial_{J}(\beta_\eta)_{I}\big]\widetilde{\dd}p^{I}\wedge\widetilde{\dd}p^{J} = 0,
\label{eqintegrability}
\end{equation}
the standard SPSM integrability condition~\eqref{eq:integrability_on_tangent_vectors} is equivalent to closure, $\widetilde{\dd}\beta_\eta = 0$. Locally on $\mathcal{S}$, the Poincar\'{e} lemma then guarantees a function $H_\eta$ satisfying $\widetilde{\dd}H_\eta = \beta_\eta$, providing a coordinate-independent integrability test even for parameter-dependent generators $\eta$.

\section{Thermodynamic Conjugate Quantities for the Two-Parameter Bardeen Family}
\label{app:Bardeen_checks}

Throughout this section, we retain the notation of the main text,
$\mathcal{M}=M_0(Q_m/g_0)^{3/2}$ and $b=g_0Q_m$.

Eliminating $C$ from the ADM mass $M=(\mathcal{M}-C/2)/G$
via the horizon condition $f(r_h)=0$ in Eq.~\eqref{eqbardeenf} of the main text gives
\begin{align}
M(r_h,Q_m)
&=\frac{r_h}{2G}+\frac{\mathcal{M}}{G}
 \left[1-\frac{r_h^3}{(r_h^2+b)^{3/2}}\right]
 \nonumber\\
&=\frac{r_h}{2G}+\frac{1}{G}
 \int_{r_h}^{\infty}r^2L(F)\,\dd r.
\label{eq:M_rH_Qm}
\end{align}
The integral representation follows from defining $u(r) \equiv \mathcal{M}r^3/(r^2 + b)^{3/2}$, which obeys the Einstein
equation $u'(r)=r^2L(F)$ and $u(\infty)=\mathcal{M}$, where
$F=Q_m^2/(2r^4)$. On this family, $S=\pi r_h^2/G$
and $Q_m$ are independent thermodynamic variables.

Using the horizon condition $f(r_h)=0$ in Eq.~\eqref{eqbardeenf} of the main text, we obtain $r_h f'(r_h)=1-2u'(r_h)$, and at fixed $Q_m$, differentiating
Eq.~\eqref{eq:M_rH_Qm} with respect to $S$ yields
\begin{align}
T_{\rm thermo}
&\equiv\left(\frac{\partial M}{\partial S}\right)_{Q_m}
=\left(\frac{\partial M}{\partial r_h}\right)_{Q_m}\left(\frac{\partial S}{\partial r_h}\right)_{Q_m}^{-1}\nonumber\\
&=\frac{1-2u'(r_h)}{4\pi r_h}
=\frac{f'(r_h)}{4\pi}\nonumber\\
&=\frac{1}{4\pi r_h}
\left[1-\frac{6\mathcal{M} b r_h^2}{(r_h^2+b)^{5/2}}\right]
=T_H.
\label{eq:TH_explicit}
\end{align}

Now we compare $\Psi_{\rm thermo}$ and $\Psi_m$. Writing $y \equiv \sqrt{2g_0^2 F}$, the Bardeen Lagrangian reads $L(F) = \frac{3M_0}{g_0^3}[y/(1+y)]^{5/2}$ with $\dd y/\dd F = g_0^2/y$, so the chain rule gives $L_F = (\dd L(F)/\dd y)(\dd y/\dd F) = \frac{15M_0}{2g_0}\,y^{1/2}/(1+y)^{7/2}$. On the magnetic solution $F = Q_m^2/(2r^4)$, we have $y = g_0 Q_m/r^2$ and hence
\begin{equation}
L_F\!\left(\frac{Q_m^2}{2r^4}\right)
= \frac{15M_0\sqrt{Q_m}}{2\sqrt{g_0}}\frac{r^6}{(r^2 + g_0 Q_m)^{7/2}}.
\end{equation}
Substituting this into Eq.~\eqref{eq:PhiB} of the main text and evaluating the elementary integral yields the horizon gauge potential
\begin{align}\label{eq:Psim_explicit}
\Psi_m &\equiv \Phi_B(r_h)
= \frac{1}{G}\int_{r_h}^{\infty}\frac{Q_m L_F}{r^2}\,\dd r \nonumber\\
&= \frac{15M_0 Q_m^{3/2}}{2G\sqrt{g_0}}
\int_{r_h}^{\infty}\frac{r^4\,\dd r}{(r^2 + g_0 Q_m)^{7/2}} \nonumber\\
&= \frac{3M_0\sqrt{Q_m}}{2G g_0^{3/2}}\left[1 - \frac{r_h^5}{(r_h^2 + g_0 Q_m)^{5/2}}\right].
\end{align}

Thermodynamically, because $S = \pi r_h^2/G$ at fixed $G$, holding $S$ fixed is equivalent to holding $r_h$ fixed. Rewriting the $Q_m$-dependent term of Eq.~\eqref{eq:M_rH_Qm} as $\frac{M_0}{G g_0^{3/2}}\big[Q_m^{3/2} - r_h^3\big(\frac{Q_m}{r_h^2 + g_0 Q_m}\big)^{3/2}\big]$ and using $\partial_{Q_m}\!\big(\frac{Q_m}{r_h^2 + g_0 Q_m}\big) = \frac{r_h^2}{(r_h^2 + g_0 Q_m)^2}$ at fixed $(r_h, g_0)$, direct differentiation gives
\begin{align}
\Psi_{\rm thermo} &\equiv \left(\frac{\partial M}{\partial Q_m}\right)_{S}
= \left(\frac{\partial M}{\partial Q_m}\right)_{r_h} \nonumber\\
&= \frac{3M_0\sqrt{Q_m}}{2G g_0^{3/2}}\left[1 - \frac{r_h^5}{(r_h^2 + g_0 Q_m)^{5/2}}\right] = \Psi_m,
\end{align}
reproducing Eq.~\eqref{eq:Psim_explicit} identically.

\end{document}